# Post-quantum cryptography readiness in higher education: Institutional governance, barriers and external prompts

Andrew Holmes, Hsia-Ching Chang, Brady D. Lund, Lalitha Nallamothula, Bryan Anderson, Hector Valdes

# Abstract

Post-quantum cryptography (PQC) migration is usually framed as a technical problem, yet for organizations that fall outside direct government mandates it is largely a governance problem. Universities illustrate this clearly. They hold student, health, and sponsored-research data that remain sensitive for decades, but U.S. federal PQC mandates do not name them, so their readiness depends on institutional decisions, vendor relationships, and sector-level guidance. This interdisciplinary study asks how higher education leaders understand their institutions' readiness for PQC. It draws on semi-structured interviews conducted in summer 2026 with 13 information technology and cybersecurity leaders at U.S. colleges and universities, organized by the technology-organization-environment framework and interpreted through collective action and assemblage perspectives from the cybersecurity governance literature. Thematic analysis showed that vulnerability accumulated through legacy systems, Internet-of-Things devices, and older encrypted records, while resilience rested on general security controls rather than quantum-specific preparation. Decentralized oversight made it hard to locate cryptography across campus, and consolidating IT under central authority was a common response. About half of participants reported no PQC plans or discussions, and only one described concrete goals. Assessments of governance readiness were divided between pessimism and cautious confidence. Funding, knowledge, and capacity were the main barriers, and participants tied progress to external prompts: federal mandates, dedicated funding, and vendor adoption. They also asked for trusted guidance that is not tied to selling products. The findings suggest that, where mandates do not apply directly, readiness depends as much on how well an institution is connected to the agencies, vendors, and sector bodies that supply standards, guidance, funding, and products as on its own technical capacity. The study offers an early empirical account of PQC readiness in a sector at the edge of the mandate regime, with implications for cybersecurity policy, institutional governance, and sector organizations, and for other jurisdictions where mandates reach universities only indirectly.

# Introduction

Migrating to post-quantum cryptography (PQC) is less of a single technical upgrade than it is a long organizational project. Public-key algorithms are embedded within network protocols, identity systems, hardware, and third-party software and institutions must first locate them before they can replace them, often without documentation to serve as a guide (Joseph et al., 2022). Researchers reviewing migration studies find that roles, steps, and terminology are still inconsistent, which leaves practitioners with little settled guidance (Näther et al., 2024). Because these transitions take years to execute, and because the date a capable quantum computer arrives (Q-day) is uncertain, how ready an organization is today largely determines how orderly its migration will be (Mosca, 2018).

Federal mandates and standards now set the pace for agencies to instigate change (Moody et al., 2026; Office of Management and Budget, 2026; The White House, 2026a), but colleges and universities face the transition under different conditions. Their IT environments are often decentralized, with departments, research labs, and vendors each running their own systems, and their funding and governance arrangements differ sharply across research universities, community colleges, and regional institutions. Evidence from other security contexts suggests that such arrangements can obscure an institution's own vulnerabilities (Sophos, 2025). However, few studies have examined how prepared higher education institutions are for PQC migration, and little is known about how the people responsible for these decisions understand their institutions' vulnerabilities, plans, and constraints.

The question matters beyond the sector. Universities hold education records, clinical and health data, and federally sponsored research, and they are linked to government, industry, and the public through shared networks, identity systems, and research partnerships. If institutions that hold long-lived sensitive data are among the last to prepare, the exposure falls on students, patients, research participants, and sponsors as well as on the institutions themselves. It also raises a governance question that applies in many countries: how should a transition that governments mandate for their own agencies reach organizations that sit outside the mandate but handle data of public importance?

This article addresses this existing gap with an interview study of 13 IT and cybersecurity leaders at U.S. colleges and universities. A companion paper from the same interviews examines leaders' own awareness and perceptions of the quantum threat (Lund et al., 2026). This study focuses on the institution rather than the individual, asking what makes institutions vulnerable or resilient, how decentralization shapes the challenge, what plans and governance structures exist, and what obstacles and accelerators leaders expect. We organize these questions through the technology-organization-environment framework, described in the Conceptual Framework section, and interpret them using collective action and assemblage perspectives from the cybersecurity governance literature.

The article makes three contributions. Empirically, it adds an early account of how higher education leaders describe institutional readiness for PQC. Conceptually, it argues that where mandates do not apply directly, readiness depends as much on how well an institution is connected to the agencies, standards bodies, vendors, and sector organizations that supply standards, guidance, funding, and products as on its internal technical capacity. Practically, it offers a baseline for institutional leaders, professional associations, and policymakers, and it identifies the conditions under which higher education may or may not move on its own. Because the transition depends as much on organizational structure, policy, and decision-making as on algorithms, the study sits at the intersection of cybersecurity, higher education governance, and technology policy.

# Literature Review

## Quantum Computing and Planning Under Uncertainty

In brief: hardware milestones and falling resource estimates have narrowed the gap between today's machines and one capable of breaking widely used public-key cryptography, and expert surveys put meaningful probability on such a machine within 10 to 15 years. Because data that must stay confidential for long periods may already be at risk, preparation cannot wait for certainty. Readers mainly interested in the institutional findings can move on to the section on cybersecurity preparedness in higher education.

Shor's (1997) algorithm established the theoretical threat to public-key cryptography, but for most of the following two decades practical quantum computing remained a laboratory pursuit. Preskill (2018) characterized the current period as the noisy intermediate-scale quantum (NISQ) era, in which devices of tens to hundreds of qubits are too error-prone to run long algorithms such as Shor's. Milestones have nonetheless accumulated. Arute et al. (2019) reported that a 53-qubit superconducting processor completed a sampling task that the authors estimated would take a classical supercomputer thousands of years, and Kim et al. (2023) presented evidence that a 127-qubit processor could produce useful results before full fault tolerance. A consensus study by the National Academies of Sciences, Engineering, and Medicine (2019) concluded that a machine capable of factoring RSA-2048 was unlikely to appear within a decade of its publication but stressed that the timeline was uncertain and that preparation should start well in advance.

The central engineering obstacle is error correction. Because physical qubits are fragile, practical algorithms require many physical qubits to be combined into a smaller number of stable logical qubits. Two recent results suggest that this barrier is beginning to yield. Google Quantum AI and Collaborators (2025) demonstrated on the Willow processor that logical error rates fell as the surface code grew, the first clear experimental evidence of operation below the error correction threshold. Bluvstein et al. (2024) demonstrated a programmable logical processor with up to 48 logical qubits on a neutral-atom platform. Industry roadmaps have since become more concrete; IBM (2025), for example, announced plans for a fault-tolerant system with 200 logical qubits capable of 100 million operations by 2029.

In parallel, algorithmic advances have sharply reduced the estimated size of a cryptographically relevant quantum computer (CRQC). Gidney and Ekerå (2021) estimated that RSA-2048 could be factored in about eight hours with 20 million noisy physical qubits. Gidney (2025) lowered that figure to fewer than one million physical qubits running for under a week, under the same hardware assumptions. Webster et al. (2026) then proposed an architecture based on quantum low-density parity-check codes that could factor RSA-2048 with fewer than 100,000 physical qubits, though this preprint relies on qubit connectivity and decoding speeds not yet demonstrated at scale. For ECC, Babbush et al. (2026) estimated that the 256-bit elliptic curve discrete logarithm could be solved by fewer than 1,450 logical qubits and under 500,000 physical qubits, roughly a 20-fold decrease from previous estimates. These decreases represent primarily improvements in algorithms and error correction rather than hardware, and thus the threat can outpace hardware roadmaps.

These developments have shaped expert opinions. Mosca (2018) framed the organizational risk as an inequality: if the time data must remain confidential plus the time it takes to migrate systems is greater than the time until a CRQC exists, that data is already at risk. In the most recent edition of the Global Risk Institute's annual expert survey, 26 respondents put the probability of a CRQC within 10 years at 28% to 49% and within 15 years at 51% to 70%, the highest probabilities observed in the series (Mosca & Piani, 2026). While the timeline remains contested, the progression of both hardware and resource estimates suggests that the window for orderly preparation is shrinking. For institutions that store long-lived sensitive data, including universities, readiness is therefore a matter of lead time rather than prediction: migration must begin before the timeline is settled.

## Post-Quantum Migration and Policy

The standardization process also showed that new algorithms carry their own risks. SIKE, an isogeny-based candidate that had advanced to the fourth round, was broken with a classical key-recovery attack that ran in about an hour on a single computer (Castryck & Decru, 2023). Rainbow, a signature finalist, was similarly broken using a laptop over a weekend (Beullens, 2022). These results underscore why experts recommend hybrid deployments that combine classical and post-quantum algorithms during the transition, along with cryptographic agility, the ability to replace algorithms without redesigning entire systems (Ott et al., 2019).

Policy has moved quickly from guidance to mandate. National Security Memorandum 10 set the goal of mitigating quantum risk across federal systems by 2035 (The White House, 2022), and the Quantum Computing Cybersecurity Preparedness Act (2022) required agencies to inventory vulnerable cryptography. The National Security Agency (2022) set Commercial National Security Algorithm Suite 2.0 timelines for national security systems, and NIST's transition guidance deprecates quantum-vulnerable algorithms after 2030 and disallows them after 2035 (Moody et al., 2026). Most recently, the Office of Management and Budget (2026) mandated civilian agencies to submit PQC migration plans within 120 days, to migrate key establishment for high-priority systems between 2028 and 2030, to migrate signatures by 2031, and to complete migration by 2035; Executive Order 14412 sets parallel deadlines for high-value and high-impact systems and calls for a contractor rule (The White House, 2026a). The European Union has established comparable milestones, requiring member states to begin transitions by the end of 2026 and protect high-risk use cases by 2030 (NIS Cooperation Group, 2025). These mandates apply directly to government agencies, but influence the vendor products, cloud services, and federally funded research partnerships which universities use.

Migration itself is widely discussed as the most challenging phase. Cryptography is embedded in protocols, libraries, hardware security modules, identity systems, and third-party software without being documented, and the first and most difficult task is developing an inventory of where vulnerable algorithms are used (Joseph et al., 2022). A systematic review of PQC migration research identified that terminology, migration steps, and organizational roles are still inconsistent, leaving practitioners without well-established best practices (Näther et al., 2024). Since large-scale cryptographic migrations are usually multi-year efforts (Mosca, 2018), current expert estimates of CRQC arrival leave little room for delay (Mosca & Piani, 2026). A recent deployment-oriented analysis in this journal likewise treats cryptographic inventories, algorithm agility, and policy coordination as the core of PQC migration, while noting that coordination across jurisdictions remains uneven (Bajrić, 2026). Like most of this work, it addresses technical and national-policy levels and does not examine higher education institutions.

## Cybersecurity Preparedness in Higher Education

The preceding review established why widely deployed public-key cryptography is vulnerable to a CRQC and why migration must begin before such a machine exists. This section focuses on the institutional setting in which that migration must take place. Higher education institutions (HEIs) are decentralized, federated data ecosystems. They hold education records protected under the Family Educational Rights and Privacy Act (1974), along with financial aid, clinical, and sponsored-research data, a mix that makes institutional cybersecurity strategy a distinct field of study (Cheng & Wang, 2022). Decentralization also produces blind spots. Kelso et al. (2025) identified 494 unique applications that educators adopted outside institutional approval, together with low awareness of the governing policies, and in a 2025 survey of 198 higher education institutions affected by ransomware, nearly half attributed unknown security gaps as the root cause (Sophos, 2025). Any cryptographic inventory compiled by central IT will therefore be incomplete if faculty tools, laboratory servers, and departmental cloud accounts sit outside its view.

HEIs are moving from compliance-driven models towards risk-based frameworks. The NIST Cybersecurity Framework (CSF) 2.0 added a Govern function that positions cybersecurity as an enterprise risk owned by leadership (National Institute of Standards and Technology [NIST], 2024d). Because campuses depend on cloud services and vendors, the Higher Education Community Vendor Assessment Toolkit (HECVAT) standardizes how institutions assess third-party security and privacy practices (EDUCAUSE, n.d.). Frameworks alone, however, do not produce preparedness. A PRISMA-based review of 56 quantum-security studies found that only 16.1% explicitly addressed governance and security policies, and it concluded that technical advances have outpaced institutional arrangements (Naranjo Cordero et al., 2026). This study therefore considers preparedness as both a policy concept and a socio-technical construct: the alignment of technical controls, organizational roles, and stakeholder perceptions.

Because preparedness depends on coordination among many actors, Christiansen et al. (2023) examined how organizations can prepare quantum-safe public key infrastructure (PKI) using collective action theory, a group-level theory of how shared resources are governed. They argue that actors need collective awareness and that self-governing shared resources like PKI tend to show boundaries, fit between costs and benefits, rule-making procedures, monitoring, and conflict resolution, and they find several of these elements missing in quantum-safe PKI. Because HEIs are federated trust domains, action by any single unit is structurally limited: one misconfigured server or compromised credential can spread risk across the institution. Christiansen et al. therefore recommend four guidelines: build awareness through existing networks, acknowledge interdependencies, develop literacy about standards and their issuers, and use realistic scenarios. Campuses also depend on resources, such as standards, mandates, funding, and shared tools, that are produced in wider arrangements of public and private actors.

## The PQC Assemblage and the U.S. Policy Landscape

An assemblage in assemblage theory refers to a set of different elements, such as people, organizations, technologies, rules, and ideas, brought together into a recognizable whole. The whole is stable enough to act as a unit but stays open to change when elements are added, removed, or reorganized (Deleuze & Guattari, 1987, as cited in Collier, 2018). Analysis looks at the relations among elements, and at how they combine, clash, and recombine, rather than at the parts alone (Deleuze & Guattari, 1987; DeLanda, 2006, as cited in Csenkey & Bindel, 2023). A campus is a familiar example: IT staff, faculty, vendors, software, and policies together make up "the university's cybersecurity," and the arrangement shifts whenever a new vendor, rule, or tool arrives.

Collier (2018) argued that an assemblage lens suits cybersecurity because security in cyberspace is provided by public and private, global and local actors whose relations are cooperative and competitive. A cybersecurity assemblage is therefore the changing configuration of governments, firms, academics, and volunteer groups that together provide security. The key process is assembly and disassembly: actors gain, give up, or transfer capacities, as when firms take on political roles while governments regulate functions once left to firms. Because states in cybersecurity have expanded rather than outsourced their role, Collier proposed five overlapping shifts: (1) underpinning technologies, where academia, government, and firms jointly built computers and networks; (2) private-sector development, as commercial growth made vendors central; (3) state realization, as governments built their own capabilities; (4) emerging hybridity and contestation, such as public-private information-sharing partnerships alongside disputes over encryption; and (5) generativity, in which unforeseen new actors, such as the antivirus industry, emerge.

Csenkey and Bindel (2023) extended this reasoning to the quantum threat, building on Collier and other studies of cybersecurity assemblages. They view a PQC assemblage as the actors, technologies, policies, and ideas that together make the quantum threat known and governable. One difference matters: incidents such as malware outbreaks usually make cyber threats visible, whereas the quantum threat must be understood and made actionable before any attack occurs. Analyzing more than 40 policy and strategy documents from Australia, Canada, the European Union, New Zealand, the United Kingdom, and the United States, they identified six linkages, or primary purposes, that connect actors and instruments: infrastructure, standardization, education, partnerships, economy, and defense. Governments now intervene mainly through standardization and regulation, and NIST's PQC standardization acts as an anchor with which other strategies synchronize. Figure 1 maps the main U.S. interventions onto these six linkages, and Appendix A lists them in date order.

**Figure 1**

*The U.S. PQC Assemblage: Policy Interventions Against the Quantum Threat, Grouped by the Six Linkages in Csenkey and Bindel (2023)*

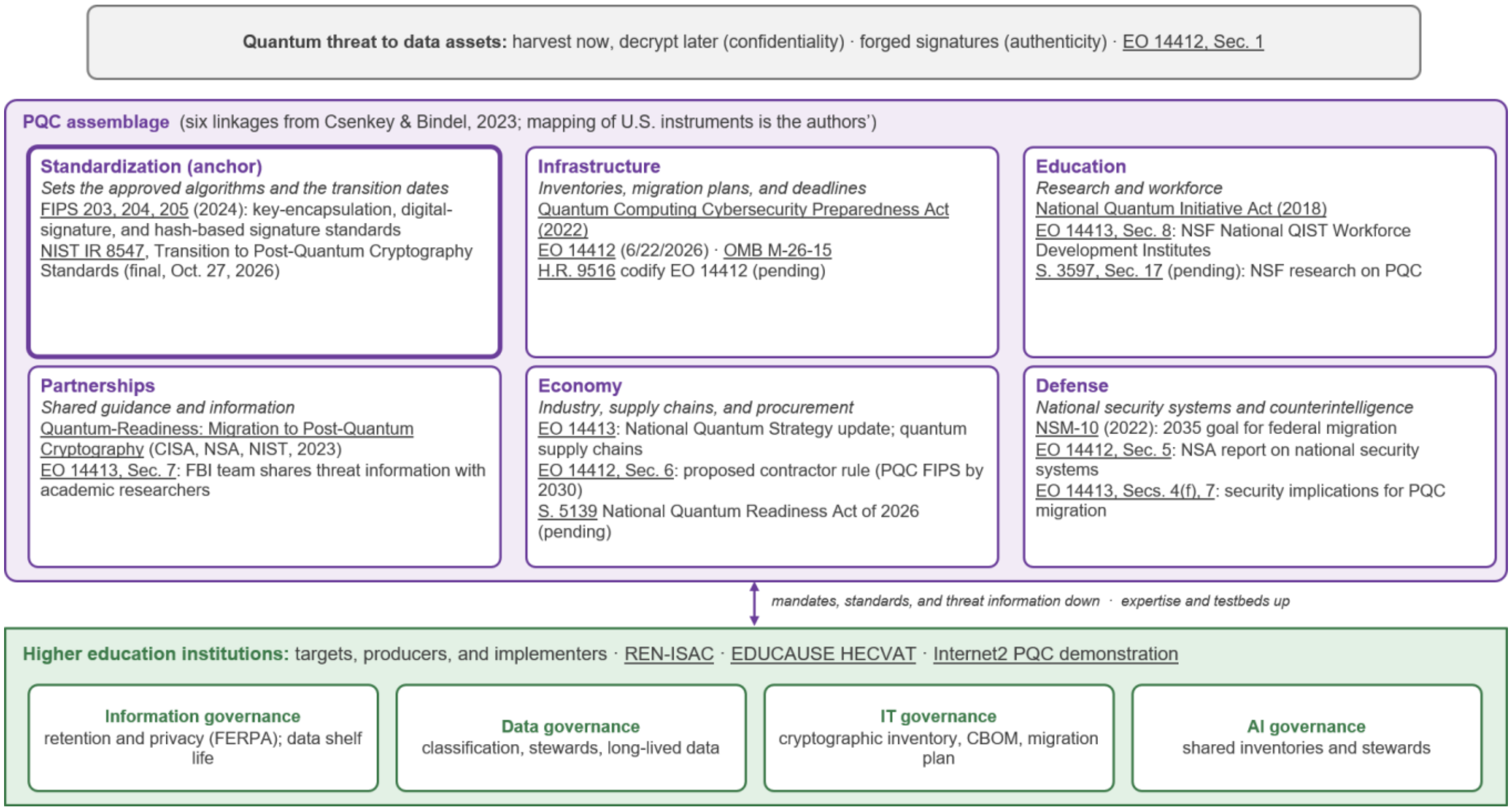

Two features of this landscape matter for higher education. First, based on a comparison of 15 national quantum strategies, development goals dominated, and although 12 included security actions, only three specified crypto-agility measures (Atladóttir et al., 2025). The U.S. Government Accountability Office (2026) likewise found that none of 24 agencies fully addressed three preparation practices, with shortfalls in expertise, inventories, and testing. Second, Executive Order 14412 and OMB Memorandum M-26-15 do not mention universities. Their likely reach is through federal contracts, via the proposed contractor rule in the order, and vendor and sponsor pressure is a reasonable inference. Executive Order 14413 addresses academia through research security and workforce provisions (The White House, 2026b).

## Data Governance as the Common Layer

Because data are the assets at risk, data governance is the layer through which quantum and AI governance reach campus operations. Abraham et al. (2019) define data governance as a cross-functional framework that treats data as a strategic asset and assigns decision rights and accountability. Janssen et al. (2020) extended these rights across the life cycle of data and algorithms as a foundation for trustworthy AI, and Mäntymäki et al. (2022) placed organizational AI governance within IT governance, partly overlapping with data governance. PQC fits this structure. Information governance, through retention and privacy obligations such as FERPA, sets how long data must remain confidential, which is the shelf-life term in Mosca's inequality. Data governance classifies these assets and assigns stewards, much as Executive Order 14412 ties its deadlines to high-value assets (The White House, 2026a). IT governance owns the cryptographic inventory, the cryptographic bill of materials (CBOM), and the migration plan. Because the same inventories and stewards serve AI governance, existing structures can carry out both transitions.

## Conceptual Framework

Readiness for a cryptographic transition is shaped by factors at several levels. The technology-organization-environment (TOE) framework offers a way to organize them. It holds that an organization's adoption of a technological innovation depends on three contexts: the technology itself and the organization's existing technical base, the organization's structure, resources, and capabilities, and the external environment of regulation, industry pressure, and suppliers (Tornatzky & Fleischer, 1990; Baker, 2012).

For PQC, each context corresponds to a concern raised in the migration literature. In the technology context, the central issues are how much vulnerable cryptography an institution has and whether it can find it, including legacy systems and embedded devices (Joseph et al., 2022). In the organizational context, the issues are governance, decision authority, funding, staffing, and knowledge, and in higher education these are complicated by the decentralized structure of universities, in which units operate with considerable autonomy and are only loosely coordinated (Weick, 1976). In the environmental context, the issues are federal and state mandates, standards, and vendor readiness, which determine when and how institutions are pushed to act.

TOE is a sensitizing framework here and not a set of hypotheses. It guided the structure of the interview questions and the way results are organized, while the analysis remained inductive. The framework is useful for this study because it separates what an institution has (its technology), how it is organized to respond (its organization), and what pushes on it from outside (its environment), and so it allows us to ask where leaders locate the main constraints on action.

Two further perspectives from the PQC governance literature, reviewed above, are used in the Discussion to interpret what participants said about the organizational and environmental contexts. Collective action theory (Christiansen et al., 2023) draws attention to the shared resources, interdependencies, and rule-making arrangements that a federated institution needs in order to act together. Assemblage theory (Collier, 2018; Csenkey & Bindel, 2023) draws attention to the wider configuration of agencies, standards bodies, vendors, sector organizations, and campus units through which the quantum threat becomes known and governable. Neither perspective shaped the interview protocol or the inductive analysis, and both are used only as interpretive lenses.

## Research Questions

Guided by the above frameworks, this study addresses four research questions:

RQ1. What aspects of their institutions' technology and organization do higher education IT and cybersecurity leaders see as making them vulnerable or resilient to quantum threats?

RQ2. How do leaders believe the decentralized structure of higher education affects the institutional challenge of preparing for post-quantum cryptography?

RQ3. What plans, policies, and governance structures related to post-quantum cryptography do leaders report, and how well do they judge existing governance and risk frameworks to be equipped for a cryptographic transition?

RQ4. What obstacles and accelerators do leaders identify, within their institutions and in the external environment, for moving higher education toward quantum-resilient infrastructure?

# Methods

The data reported here come from the same set of semi-structured interviews described in Lund et al. (2026). This format was chosen because the topic has received little empirical attention and because it allowed every participant to address a common set of questions while still elaborating on issues they considered important. The aim was to document practitioners' views of institutional readiness for a cryptographic transition, not to test hypotheses.

Participants were IT and cybersecurity leaders at U.S. colleges and universities. Sampling was purposive, aiming for variety in institution type, size, region, and role, and invitations were emailed to addresses listed on institutional websites. Participant characteristics are described at the start of the Results.

Interviews took place on Zoom in Summer 2026 and were recorded with permission. This paper draws on the part of the protocol addressing institutional readiness: seven open-ended questions (see Appendix B) covering institutional vulnerability and resilience, including the effect of decentralized governance; current plans and the adequacy of governance and risk frameworks; obstacles to and accelerators of progress; and what institutional, sector, or policy changes would be needed to move higher education toward quantum-resilient infrastructure. The protocol's institutional-readiness items were organized around the technology, organization, and environment contexts of the TOE framework (Tornatzky & Fleischer, 1990), which informed the content of the questions but not the analysis, which proceeded inductively. Collective action and assemblage perspectives were introduced after data collection and are used only to interpret the findings in the Discussion.

Audio recordings were transcribed and stripped of identifying information. Transcripts were analyzed thematically following Clarke and Braun (2017). Initial codes were developed inductively from participants' own wording, and the team then refined the themes over repeated discussions, settling disagreements by consensus, until members agreed the themes represented the data. Answers often spanned several themes, so themes overlap. A participant who raised a theme more than once still contributes only one count to it.

# Results

This section covers participants' answers about institutional readiness, in the order of the interview questions: vulnerability and resilience, decentralization, current plans and governance, and then obstacles and accelerators. Answers frequently touched on more than one theme, so each figure counts how many participants raised a theme, and categories are not mutually exclusive unless noted. Participant labels (P1-P13) are used throughout, and all quotations are verbatim.

## Participant Characteristics

Participants were 13 IT and cybersecurity leaders. Most held the title of chief information officer ($n = 5$) or IT director ($n = 6$); one was a chief information security officer and one a network administrator. Experience was extensive but varied widely: years in IT or cybersecurity averaged 24.0 (median = 28, range = 3-45), and years in higher education averaged 18.3 (median = 20, range = 3-29). Five participants worked at research universities and five at community colleges, with two at regional or teaching-focused universities and one at a liberal arts university. By enrollment, five institutions had fewer than 5,000 students, four had between 5,000 and 15,000, and four had between 15,001 and 30,000.

## Institutional Vulnerability and Resilience

Participants' accounts of what makes their institutions vulnerable or resilient focused on a relatively small number of structural conditions (Figure 2). Dependence on vendors was the most ambiguous of these, and participants explicitly described it as cutting both ways. P4 called it "a mixed bag," crediting vendors with putting the institution "ahead of the curve" while acknowledging that "we kind of have to kind of follow their lead." P3 framed the same dependence as a question of cost and timing: whether platforms used for 20 years would be updated at all, "and at what cost?" Resource limits were the other prominent theme, with P13 stating that the institution's security posture "can only hold back mid-level attacks and below."

Resilience in face of these concerns rested largely on existing controls and architecture rather than on any quantum-specific preparation. P9 hoped that "our strict policies and the number of roadblocks to the data we have in place will suffice," and P10 pointed to measures such as phishing-resistant multifactor authentication and tighter access controls. Vulnerabilities, by contrast, clustered around what institutions have accumulated over time: legacy systems and IoT devices that are "not well maintained or updated" (P6), and older encrypted records that "could become trivial to decrypt" (P7). Participants who described a lean or centralized IT environment saw it as an advantage for responding quickly.

***Figure 2***

*What aspects of your institution's infrastructure or organizational structure do you think make it particularly vulnerable, or resilient, when it comes to quantum threats?*

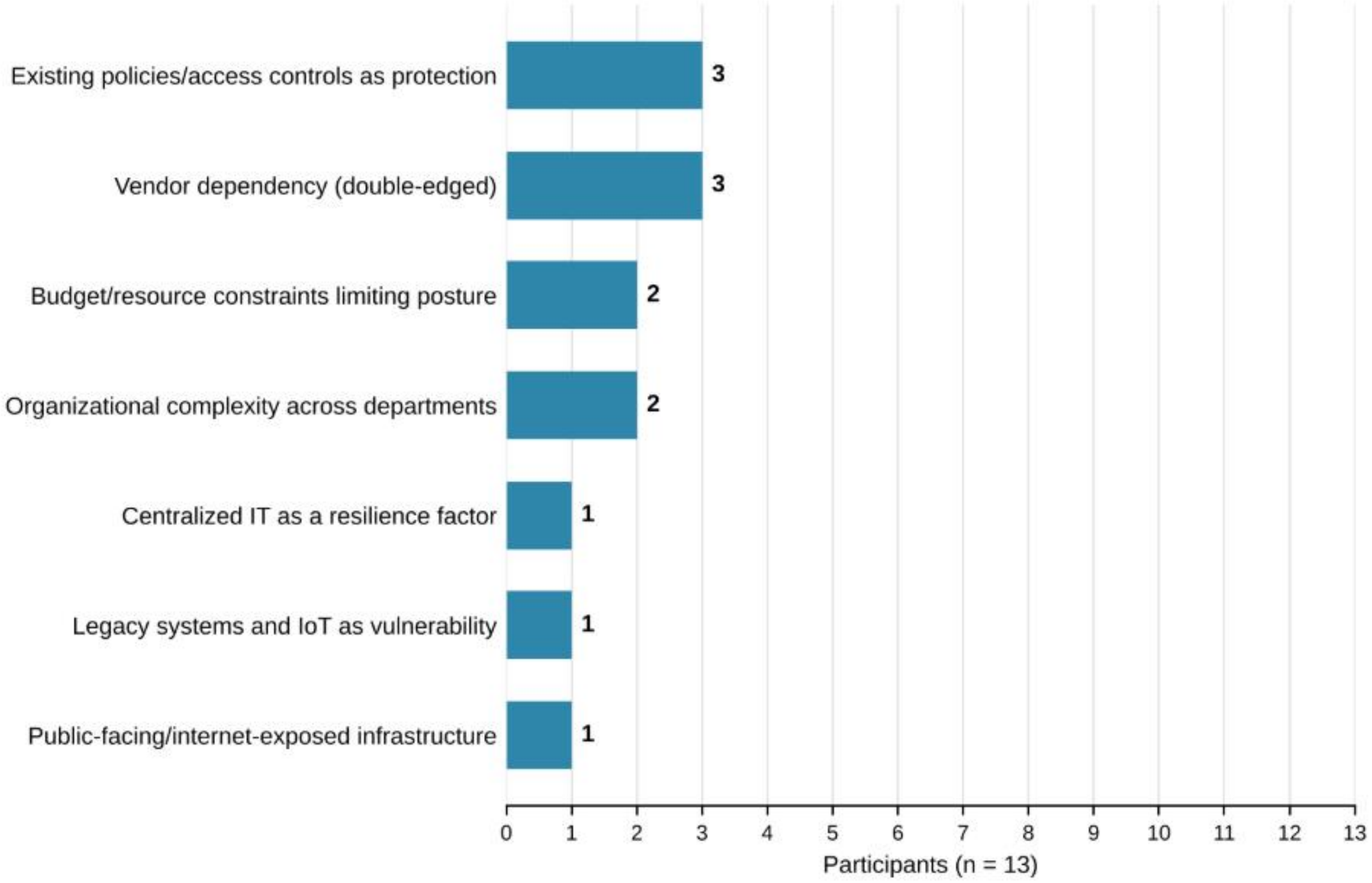

## The Effect of Decentralization

Responses to the question on decentralization were mixed (Figure 3). The most common view was that fragmented oversight makes the problem harder, primarily because institutions cannot protect what they cannot see. P12 explained that departments "work with different vendors, making it difficult to identify every place encryption is used," and P3 described a learning management system run by a separate academic unit, which creates "the risk of the unknown" and "really shows where your policies and procedures may have been lacking." The response to that fragmentation was frequently centralization. P2 described a campus consolidation effort in which decentralized IT units were brought under a single reporting line, and P10 argued that "Central IT security must have authority across the campus," adding that most of the ransomware events they knew of "came from distributed IT departments."

A smaller group of participants argued against the premise that decentralization raises the stakes for quantum specifically. P7 and P13 both argued that the underlying weakness is human behavior, which quantum does not alter. In P7's words, "The same risk profile that is based on human behavior survives post-quantum encryption," and P13 held that social engineering "will always remain our number one vulnerability."

**Figure 3**

*How does the decentralized nature of higher education (e.g., semi-autonomous departments, diverse user groups) affect how you think about this challenge?*

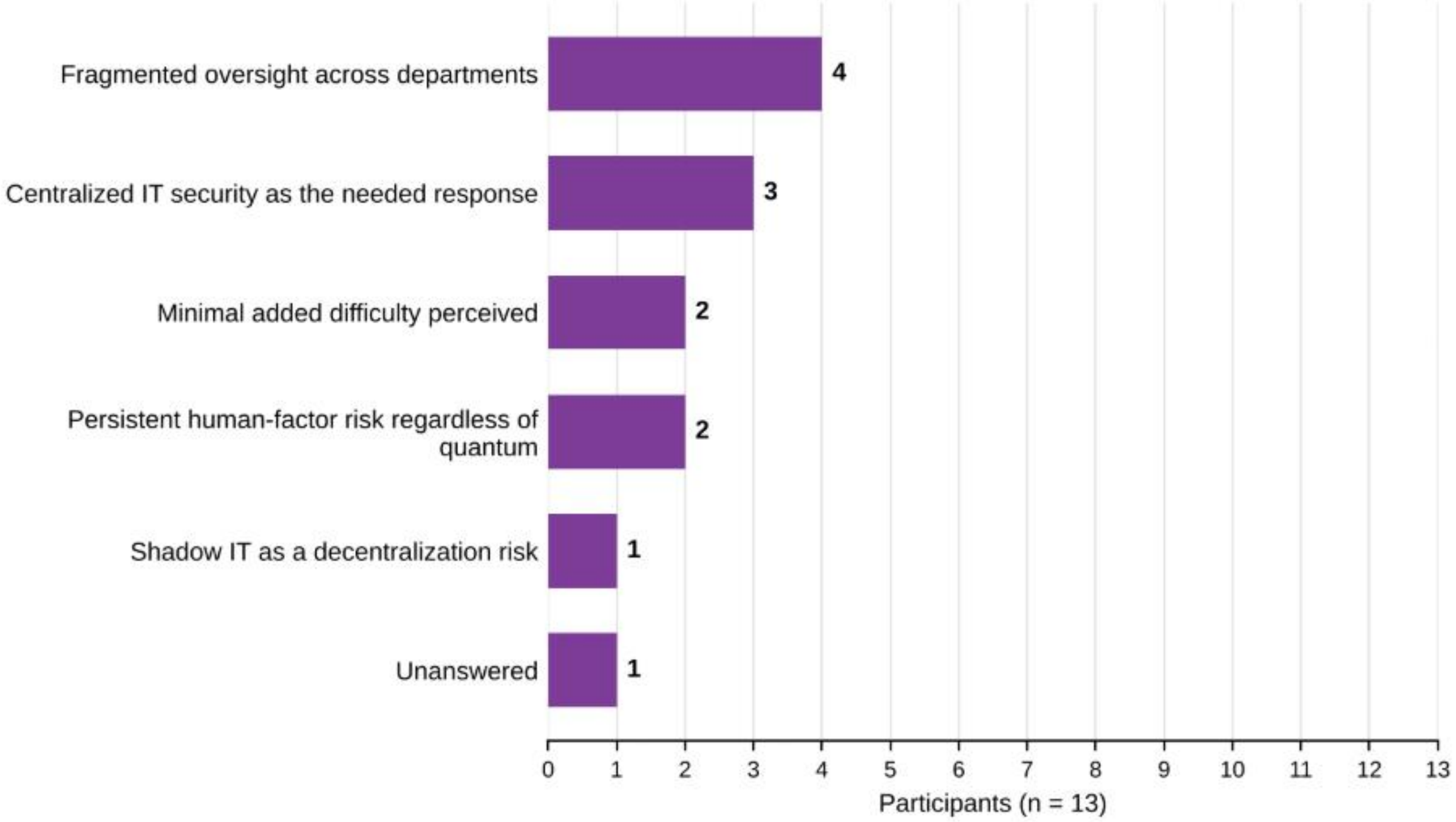

## Current Plans and Governance Readiness

Evidence of institutional preparation for quantum threats was sparse (Figure 4). About half of participants reported no plans or discussions at all, and in at least one case the topic was simply absent from established channels: "It is not mentioned in any of our COA calls or any of our security calls with the system office" (P1). Most of the remaining activity was informal and, in some cases, driven by vendors, which created its own problem. P3 described having to separate "what is the vendor's trying to sell something versus what is the real threat," and identified that as an area where the institution needed help. Only one participant reported planning with concrete goals, expecting network infrastructure and encryption to be "quantum resistant by 2030" (P7), and another had begun discussions only after the federal executive order (P10). Where funding was available, other needs took precedence; P13 recalled that a budget surplus allowed the idea to be considered only "briefly," leaving it a "low-priority 'nice to have.'"

Assessments of governance readiness were divided between pessimism and cautious confidence (Figure 5). The pessimistic participants were direct ("Their grade will be an F," P1; "Nobody talks about quantum here," P5), and P12 specified what was missing: "a stronger cryptographic inventory, dedicated resources, and clear coordination with our technology vendors." The confident participants typically reasoned by analogy to earlier technology shifts. P10 noted that "AI security fits nicely into our existing structure, so I think quantum will as well," treating existing frameworks as an adaptable foundation. For community college participants, governance was also understood as externally anchored: P3 observed that much of the institution's governance is set at the state level, and that inclusion of post-quantum requirements in state frameworks "may also be a source of funding." Even among the confident, cost was a recurring qualifier, as P13 put it: "cost would be the main prohibitor." Notably, P11 rated governance poorly for a different reason, arguing that quantum is "more of a 2030s problem, so it hasn't been a governance priority."

**Figure 4**

*To your knowledge, does your institution have any existing plans, policies, or conversations underway related to post-quantum cryptography?*

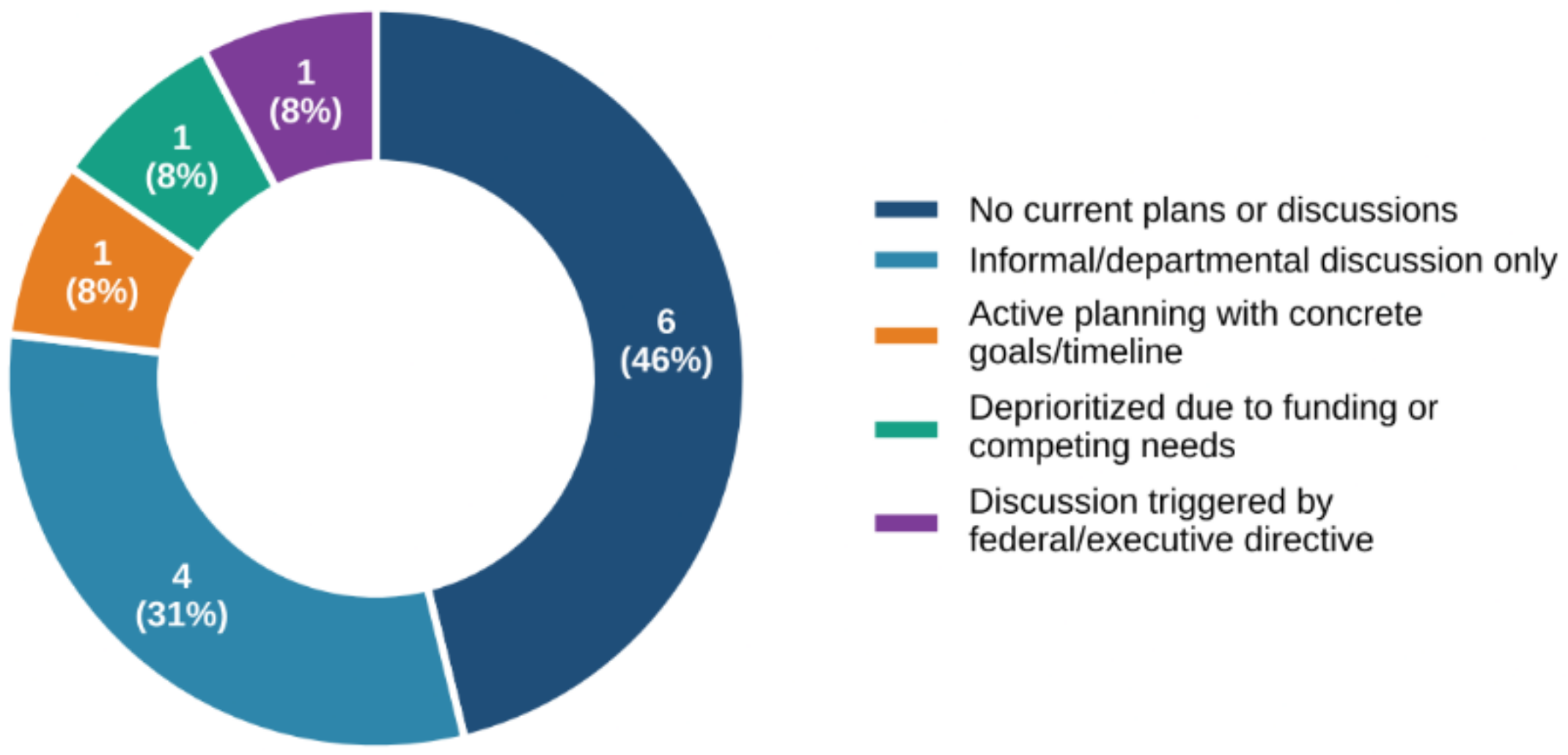

**Figure 5**

*How well do you feel your current governance structures and risk management frameworks are equipped to support a major cryptographic transition?*

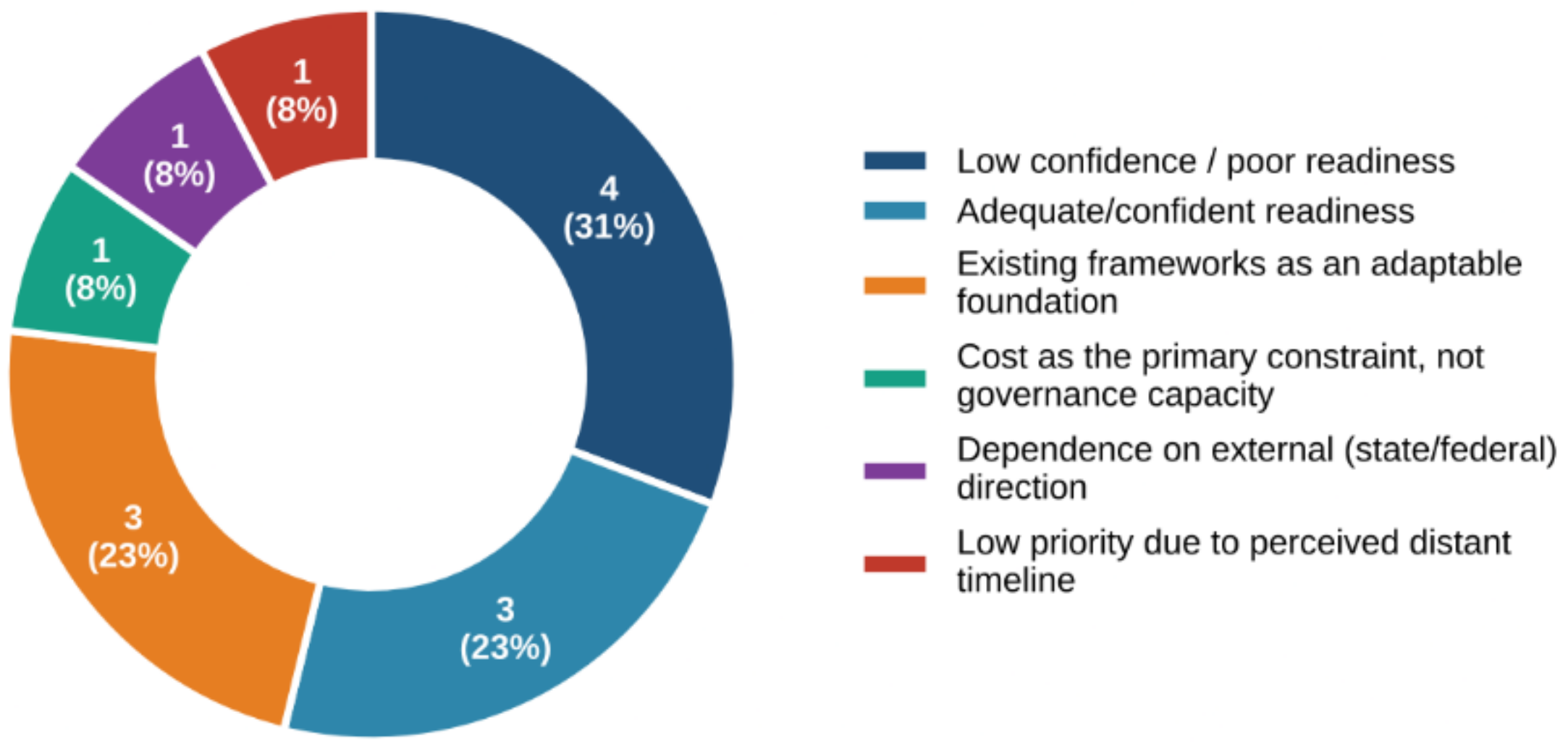

## Obstacles and Accelerators

Participants identified funding, knowledge, and capacity as the main obstacles to near-term movement (Figure 6). Funding was the most frequently cited and was often stated tersely ("Money," P1; "Dollars and human resourcing," P11), though P13 added that justifying the cost would itself require "a strong strategy to convince administration of its necessity." The knowledge barrier was framed as a problem of trust as much as expertise. P3 wanted "clear guidance from a government agency or someplace similar, who doesn't have an interest in selling you something," which reflects the vendor-dependence theme that surfaced earlier, while P2 emphasized the difficulty of establishing "a common understanding of what the risk factor is" among people who do not work with it daily. P7 raised a less common but consequential point, that the institution's ability to act depends on "vendor capacity, understanding, and ability to deliver."

**Figure 6**

*What do you see as the biggest obstacles to your institution moving toward post-quantum cryptography in the near term?*

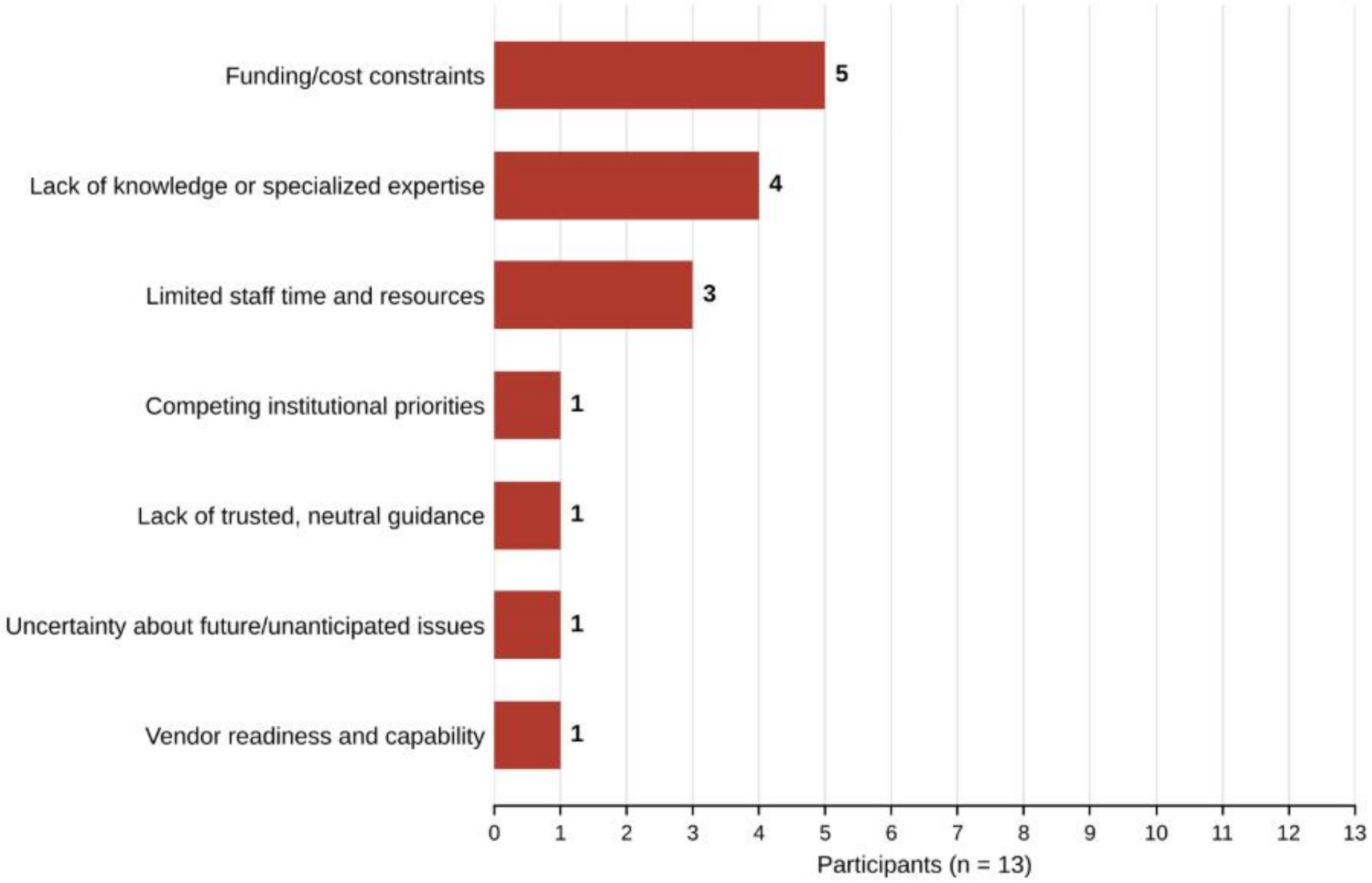

The accelerators participants proposed, and the conditions they said would be needed for sector-wide change, overlapped considerably (Figure 7). Policy and regulatory mandates, dedicated funding, and vendor adoption appeared in both sets, which suggests that participants see institutional action as contingent on external prompts. P4 was explicit about this: "this is not an issue that's going to be discerned at the local organizational level. This is not going to be on anybody's radar." Similarly, P10 reasoned that without policy "you'll have some institutions much further along than others." Vendor and industry adoption was treated as a precondition rather than a lever the institution controls. P11 stated, "We're not in the business of inventing new cryptography standards," and would follow once major technology providers moved. Two participants pointed to the threat itself as the missing catalyst, wanting "publicized, realized threats" that would let administrators "visualize the risk" (P13). Some factors appeared in only one set: clear standards and readiness guidance were raised as accelerators at the institutional level, whereas a systematic cryptographic inventory was raised only as a sector-level requirement. Participants also differed on the threat evidence that would persuade them; P11 expected a decisive change only if attacks became cheap enough for a profit-motivated criminal, "maybe $25K or under."

**Figure 7**

*What could accelerate progress at your institution, and what would it take to move higher education toward quantum-resilient infrastructure?*

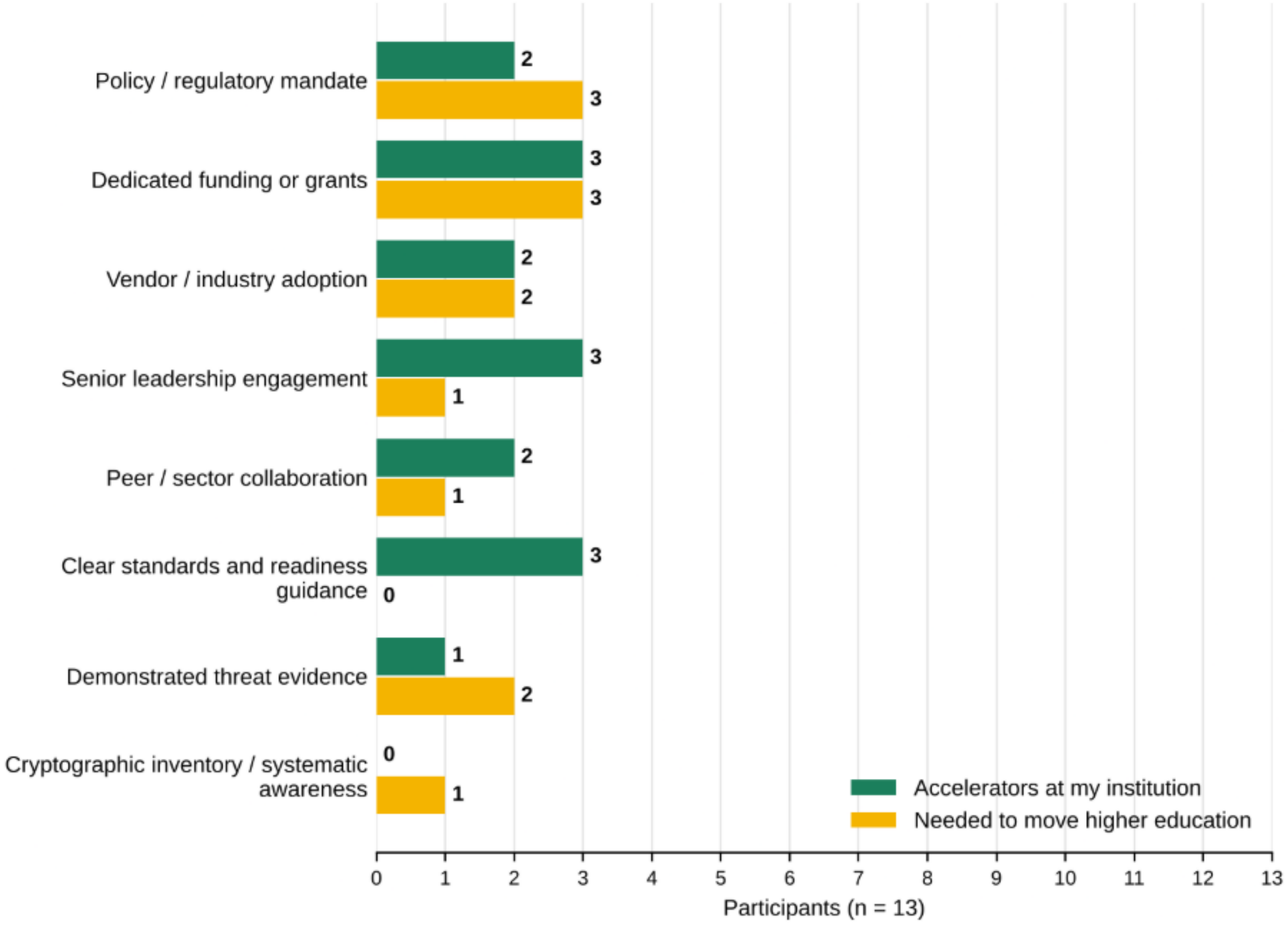

# Discussion

In these interviews, higher education IT and cybersecurity leaders located the main constraints on post-quantum readiness in their organizations and in the external environment more than in the technology itself. Preparation was sparse, assessments of governance readiness were divided between pessimism and cautious confidence, and participants tied institutional action to prompts from outside the institution, namely mandates, funding, and vendor adoption. This section considers what the findings suggest for each research question, interprets them through the TOE framework and the collective action and assemblage perspectives reviewed above, and draws out implications for institutional planning.

## Vulnerability, Resilience, and Decentralization (RQ1 and RQ2)

Within the technology context, participants described vulnerability as something accumulated over time: legacy systems, IoT devices, and older encrypted records. Resilience, by contrast, rested on existing controls and architecture, such as strict policies, phishing-resistant multifactor authentication, and tighter access controls, rather than on quantum-specific preparation. This pattern fits the migration literature's emphasis on the cryptographic inventory as the first and hardest task (Joseph et al., 2022), and it is consistent with the finding that technical advances in quantum security have outpaced institutional arrangements (Naranjo Cordero et al., 2026). Dependence on vendors was described as cutting both ways, which places vendors at the boundary between the technology and environment contexts: they supply the products institutions must adopt, but, as P4 put it, "we kind of have to kind of follow their lead".

Participants' views of decentralization were mixed, but the most common account was one of visibility. Institutions cannot protect what they cannot see, and departments that work with their own vendors make it "difficult to identify every place encryption is used" (P12). This echoes evidence that educators adopt many tools outside institutional approval (Kelso et al., 2025) and that unknown security gaps are a leading cause of ransomware incidents in education (Sophos, 2025). It also suggests why decentralization matters for PQC in particular: a cryptographic inventory is a precondition for migration, and one compiled by central IT would be incomplete where units operate with considerable autonomy (Weick, 1976). The response several participants described, consolidating IT units under a single reporting line and giving central IT security authority across campus, is a response to this visibility problem. The minority view that decentralization does not change the quantum challenge, because the weakest link remains human behavior, is not necessarily in conflict with this account. Participants who held it were describing the source of risk; those who emphasized visibility were describing what institutions need in order to migrate.

### Plans and Governance (RQ3)

Evidence of preparation was sparse. About half of participants reported no plans or discussions, and at least one noted that the topic was absent from the established channels through which colleges coordinate with system offices. Only one participant described concrete goals. Governance assessments split between pessimism and confidence, and the confident participants usually reasoned by analogy to earlier technology shifts, as when P10 observed that "AI security fits nicely into our existing structure, so I think quantum will as well." The data governance perspective reviewed above gives that analogy some support. If information governance sets how long data must remain confidential, data governance classifies assets and assigns stewards, and IT governance owns the cryptographic inventory and migration plan, then existing structures could in principle carry both the AI and the quantum transitions. The pessimistic participants, however, named what such structures currently lack: a stronger cryptographic inventory, dedicated resources, and clear coordination with vendors (P12). The confidence that existing frameworks can adapt therefore appears to rest on structures that, according to other participants, have not yet been given the inventory, resources, or ownership that PQC would require. For community college participants, governance was also anchored outside the institution, in state frameworks that could carry post-quantum requirements and funding (P3), a reminder that governance in this sector is partly set by actors beyond the campus.

### Obstacles and Accelerators (RQ4)

Funding, knowledge, and capacity were the obstacles participants named most. The knowledge barrier was framed as a problem of trust as well as expertise: participants wanted guidance from a source "who doesn't have an interest in selling you something" (P3). Accelerators and sector-level conditions overlapped considerably and were largely external: policy and regulatory mandates, dedicated funding, and vendor and industry adoption. P4's view that this "is not an issue that's going to be discerned at the local organizational level" and P11's observation that institutions are "not in the business of inventing new cryptography standards" both locate the capacity to act outside the campus.

The collective action perspective offers one way to read these accounts. Christiansen et al. (2023) found that self-governing shared resources such as PKI tend to show clear boundaries, a fit between costs and benefits, rule-making procedures, monitoring, and conflict resolution, and that several of these are missing in quantum-safe PKI. Participants' calls for mandates, dedicated funding, and neutral guidance map onto the missing rule-making and cost-benefit elements. The assemblage perspective points to the same conclusion from a different direction. In this view, the quantum threat has to be made known and actionable before any incident occurs (Csenkey & Bindel, 2023), and it is made so by a configuration of agencies, standards bodies, vendors, and sector organizations in which NIST's standardization acts as an anchor (Figure 1). Executive Order 14412 and OMB Memorandum M-26-15 do not name universities, so the instruments in this assemblage reach campuses mainly through federal contracts, vendors, and sponsors. That is consistent with participants' description of vendor adoption as a precondition rather than a lever they control, and with P13's wish for "publicized, realized threats" that would let administrators "visualize the risk." Taken together, the TOE framework and these two perspectives suggest that institutional readiness is not only an internal property of a campus but a function of how well the campus is connected to the wider arrangements that supply standards, guidance, funding, and products.

## Implications for Institutional Planning

The federal phases offer a sequence that institutions could align with even where mandates do not apply directly. The following is drawn from the literature cited above and was not tested in this study, but it speaks to gaps that participants described, particularly the absence of an inventory and of clear ownership.

- **2026-2027, discovery and planning.** Name an accountable PQC lead, and inventory cryptography, including faculty-adopted tools, following the roadmap and inventory steps in the 2023 federal fact sheet and OMB's first phase (CISA et al., 2023; Office of Management and Budget, 2026). Data stewards and research offices can classify long-lived and sponsored data; speakers at EDUCAUSE '26 prioritized health data and military-backed research (Sourwine, 2026).
- **2026-2028, ask and pilot.** Build vendor questions into procurement and HECVAT reviews (Australian Signals Directorate's Australian Cyber Security Centre [ASD's ACSC] et al., 2026; EDUCAUSE, n.d.), and re-evaluate products that will not support PQC by 2030 (Sourwine, 2026). Test in shared environments such as Internet2's FIPS 203 demonstration across a 1,390-mile backbone span (Sears, 2026).
- **2028-2031, migrate by priority.** Move key establishment for long-lived data first, then signatures, keeping systems crypto-agile so that algorithms can be swapped (Moody et al., 2026; The White House, 2026a).
- **By 2035, finish and retire.** Remove quantum-vulnerable algorithms as NIST disallows them.

Roles follow the same logic. Boards and senior leaders own quantum risk under the CSF 2.0 Govern function (NIST, 2024d). CIOs and CISOs lead the inventory, procurement officers and counsel manage vendor terms, faculty cryptographers explain standards and comment on NIST drafts, and academic programs build the workforce that Executive Order 14413 prioritizes (The White House, 2026b). Mutual support runs through sector intermediaries: REN-ISAC supports information sharing among nearly 800 research and education institutions (REN-ISAC, n.d.), and EDUCAUSE maintains the HECVAT.

The actors in the PQC assemblage must also learn to communicate, coordinate, and collaborate. Kong et al. (2024) found that the institutional, organizational, and policy aspects of quantum-safe transitions are interconnected while solutions remain scattered, which resembles participants' accounts of activity that is informal and, in some cases, vendor-driven. The convergence of AI and quantum computing raises the stakes, since both are dual-use technologies and the PQC transition requires global collaboration, comprehensive testing, and integrated standards (Khawar et al., 2026). On campus, AI governance and PQC migration fall to the same CIO and CISO offices and draw on the same data inventories, so the shared data governance layer is where both signals converge. University experts can also help close the expertise gap that the U.S. Government Accountability Office (2026) identified, while agencies and sector bodies supply the standards, timelines, and tools that no single campus can produce alone. P3's request for guidance from a source with no interest in selling products suggests that this role is currently unfilled for higher education.

## Beyond the United States

The study sampled U.S. institutions, but the mechanism it points to is not specific to the United States. Governments elsewhere are also setting cryptographic timelines for agencies and critical infrastructure. The European Union's coordinated roadmap asks member states to begin transitions by the end of 2026 and to protect high-risk use cases by 2030 (NIS Cooperation Group, 2025), and a recent analysis summarizes the UK National Cyber Security Centre's three-phase timeline to 2035 as aimed mainly at large organizations and operators of critical national infrastructure (Bajrić, 2026). Agencies in Australia and the United States have jointly issued questions that organizations can put to their vendors (ASD's ACSC et al., 2026). Whether universities in these jurisdictions are reached directly, or only through contracts, procurement, and sector bodies, is an open empirical question. Comparative work would show whether the pattern reported here, institutional action contingent on external prompts, holds where the mandate regime differs, and whether universities with international research partnerships face inconsistent expectations from different governments.

## Limitations and Future Research

Several limitations should be noted. The sample of 13 leaders is small, interviews were brief, and participants were recruited from public email addresses, so those who responded may differ from those who did not in their interest in the topic. Participants described their institutions' vulnerabilities and plans from their own perspective; these accounts were not checked against technical audits, inventories, or policy documents. The collective action and assemblage perspectives were not used to design the protocol or the inductive analysis, so the readings offered here are interpretive. Themes were counted descriptively and cannot be generalized to all institutions, and the study includes only U.S. institutions at one point in time, in the summer of 2026.

Future research could pair leaders' accounts with technical cryptographic inventories and reviews of institutional policy documents, test whether governance structure or degree of centralization predicts readiness in larger samples, and compare research universities, community colleges, and regional institutions. Studies could also examine how sector intermediaries such as EDUCAUSE and REN-ISAC might serve as the neutral channel participants requested, and whether implementing the phased sequence above changes institutional readiness over time.

## Conclusion

This interview study of 13 higher education IT and cybersecurity leaders suggests that institutional readiness for post-quantum cryptography is at an early stage. Leaders described vulnerabilities that accumulate with legacy systems and decentralized oversight, resilience that rests on general security controls rather than quantum-specific preparation, and little formal planning. Views of governance readiness were divided, and obstacles centered on funding, knowledge, and capacity. Participants tied meaningful progress to prompts from outside the institution, namely mandates, dedicated funding, and vendor adoption, and they asked for trusted guidance that is not tied to selling products.

The findings point to the conditions under which higher education may or may not move on its own. Without direct application of federal mandates, institutions depend on contracts, vendors, sponsors, and sector organizations to carry requirements and guidance to campus, and on internal structures, such as data governance, to assign ownership and build the cryptographic inventory that migration requires. Because the sample is small and exploratory, these conclusions offer a baseline rather than a generalization. Larger studies, technical inventories, and evaluations of sector-level guidance would show how widely the patterns hold and which arrangements best support institutions through the transition. For cybersecurity policy more broadly, the findings suggest that mandates written for government agencies cannot be assumed to reach the other organizations that hold long-lived sensitive data. Whether they do is shaped by contracts, procurement, and guidance, so making that reach explicit is a governance decision as much as a technical one.

# Appendix A. U.S. Policy Interventions on the Quantum Threat

**Table 1**

*U.S. Policy Interventions on the Quantum Threat and the PQC Transition Timeline*

| Date | Official title | What it does | What it means for higher education |
| --- | --- | --- | --- |
| 2016-Aug. 2024 | FIPS 203, 204, and 205 (Module-Lattice-Based Key-Encapsulation Mechanism Standard; Module-Lattice-Based Digital Signature Standard; Stateless Hash-Based Digital Signature Standard; NIST, 2024a, 2024b, 2024c) | Approved new encryption and digital-signature methods, chosen in an open international competition run by NIST | The algorithms to require of vendors; academic cryptographers took part in the process |
| Dec. 2018 | National Quantum Initiative Act (Pub. L. 115-368) | Created the federal quantum research program, centers, and workforce funding | Research funding and training pipelines for campuses |
| 2022 | NSM-10, Promoting United States Leadership in Quantum Computing While Mitigating Risks to Vulnerable Cryptographic Systems (The White House, 2022); Quantum Computing Cybersecurity Preparedness Act (Pub. L. 117-260) | Set 2035 as the federal goal for finishing migration; required federal agencies to inventory systems and plan migration | Applies directly to federal agencies only; a model for campus inventories |
| Aug. 2023 | Quantum-Readiness: Migration to Post-Quantum Cryptography (CISA, NSA, and NIST; CISA et al., 2023) | Tells every organization to build a roadmap, an inventory, and a vendor plan | A ready starting template for campus planning |
| Apr. 2026 (pending) | National Quantum Initiative Reauthorization Act (H.R. 8462; S. 3597) | Would renew the quantum program; committee amendments add state and local PQC transition support and a | Possible research and PQC support; not yet law |

| Date | Official title | What it does | What it means for higher education |
| --- | --- | --- | --- |
| | | report on quantum cyber risks | |
| June 22, 2026 | Executive Order (EO) 14412, Securing the Nation Against Advanced Cryptographic Attacks (The White House, 2026a) | Agencies name PQC migration leads; high-value and high-impact systems move to PQC by 2030 (key establishment) and 2031 (signatures); a proposed rule would require federal contractors to follow the PQC standards by 2030 | Universities are not named, but contracts and vendors carry the requirements to campus |
| June 22, 2026 | EO 14413, Ushering in the Next Frontier of Quantum Innovation (The White House, 2026b) | Updates the national quantum strategy; creates an FBI team to share threat information with academic researchers; funds NSF workforce institutes; asks agencies to assess PQC migration implications | Research security and workforce funding opportunities |
| June 24, 2026 | Office of Management and Budget (OMB) Memorandum M-26-15, Execution of the Migration to Post-Quantum Cryptography (OMB, 2026) | Sets five phases: plan and inventory (2026-2027), pilots, key establishment, signatures, then everything else by 2035 | A phase model campuses can borrow |
| June-July 2026 (pending) | H.R. 9516, a bill to codify EO 14412; S. 5139, National Quantum Readiness Act of 2026 | Would turn the orders into statute | Mandates may outlast administrations; watch for changes |
| Oct. 27, 2026 | NIST IR 8547 (final), Transition to Post-Quantum Cryptography Standards (Moody et al., 2026) | NIST will deprecate quantum-vulnerable public-key cryptography (RSA, ECDSA, Diffie-Hellman) after 2030 and disallow it after 2035 | The date to align campus roadmaps with |
| Nov. 2026 | Post-Quantum Questions to Ask Your Vendors (ASD's ACSC et al., 2026) | Gives questions on locating, assessing, and prioritizing quantum-vulnerable products | Questions for procurement and HECVAT |

| Date | Official title | What it does | What it means for higher education |
| --- | --- | --- | --- |
| | | | reviews |
| Dec. 2026-Dec. 2027 | Deliverables due under EO 14412 and EO 14413 | Updated National Quantum Strategy and contractor rule proposal (about December 2026); CISA cryptographic bill of materials (CBOM) guidance (about March 2027); NIST migration pilot (December 2027) | Watch list for new requirements |

*Note.* CBOM = cryptographic bill of materials; CISA = Cybersecurity and Infrastructure Security Agency; NSA = National Security Agency; ASD's ACSC = Australian Signals Directorate's Australian Cyber Security Centre; HECVAT = Higher Education Community Vendor Assessment Toolkit. Pending bills are not law. Status as of November 8, 2026.

# Appendix B. Interview Protocol

The items analyzed here fall into four thematic areas:

## 1. Institutional Vulnerability and Context

- What aspects of your institution's infrastructure or organizational structure do you think make it particularly vulnerable, or resilient, when it comes to quantum threats?
- How does the decentralized nature of higher education (e.g., semi-autonomous departments, diverse user groups) affect how you think about this challenge?

## 2. Current Preparedness and Governance

- To your knowledge, does your institution have any existing plans, policies, or conversations underway related to post-quantum cryptography?
- How well do you feel your current governance structures and risk management frameworks are equipped to support a major cryptographic transition?

## 3. Barriers and Enablers

- What do you see as the biggest obstacles to your institution moving toward post-quantum cryptography in the near term?
- Are there factors - either internal or external - that you think could accelerate progress on this issue at your institution?

## 4. External Pressures and the Path Forward

- What do you think it would take at the institutional, sector, or policy levels to move higher education meaningfully toward quantum-resilient infrastructure?